\pdfoutput=1
\documentclass[sigconf,nonacm]{acmart}

\AtBeginDocument{%
  }

\renewcommand\footnotetextcopyrightpermission[1]{}

\usepackage{amsmath}
\usepackage{booktabs}
\usepackage{caption}
\usepackage{subcaption}
\usepackage{hyperref}
\usepackage{xcolor}
\usepackage{multirow}
\usepackage{tabularx}
\usepackage{graphicx}
\graphicspath{{figs/}}
\DeclareGraphicsExtensions{.pdf,.jpeg,.png}

\newcommand{\rev}[1]{#1}

\begin{document}

\title[Hardblocks Without the Hard Work]{Hardblocks Without the Hard Work:\\ A Retargetable Compilation Framework for DL-Optimized FPGAs}

\author{Ruthwik Reddy Sunketa}
\affiliation{%
  \institution{Arizona State University}
  \country{}}
\email{rsunketa@asu.edu}

\author{Abhishek Kumar Jain}
\affiliation{%
  \institution{AMD}
  \country{}}
\email{abhishek.kumar.jain@amd.com}

\author{Aman Arora}
\affiliation{%
  \institution{Arizona State University}
  \country{}}
\email{aman.kbm@asu.edu}

\renewcommand{\shortauthors}{Sunketa et al.}

\begin{abstract}

FPGA architectures increasingly incorporate domain-specific hardblocks to accelerate deep learning (DL) inference, particularly General Matrix Multiplication (GEMM), which dominates DL computation.
Examples include Altera AI Tensor Blocks, Tensor Slices, AzureLily analog dot-product engines, and the dot-product mode of AMD DSP58 blocks.
Realizing the performance of these hardblocks currently requires manual RTL design. The designer must understand the hardblock microarchitecture, instantiate it in RTL, and manage tiling and control logic.
This challenge also limits FPGA architecture exploration. Evaluating a new FPGA hardblock requires realistic workloads that exercise the block. Reworking existing benchmark suites to use new hardblocks is manual, time-consuming, and error-prone.
We present an automated compilation framework, ATLAS, that converts a high-level DL model description to a hardware implementation on an FPGA with custom DL-optimized hardblocks, requiring no manual RTL design or explicit hardblock instantiation from the end user.
We evaluate ATLAS on hardblocks across three granularities: dot-product (DSP block in sum-of-products mode), matrix-vector (Matrix-Vector Engine, MVE), and matrix-matrix hardblocks (Tensor Slice). \rev{On full MLP, CNN, and Transformer models, ATLAS improves efficiency over the hls4ml baseline by 2.1$\times$ to 7.8$\times$ across the three architectures by automatically using the hardblocks, and reaches 90\% of the efficiency of handwritten RTL while requiring the same input as hls4ml.}
We conduct two case studies showcasing how ATLAS enables
(1) rapid architecture exploration of FPGAs with new hardblocks (MVE) by generating designs using the blocks, and
(2) seamless programmability of existing FPGAs with hardblocks (AMD DSP58 sum-of-products mode).
Our results show that the proposed approach provides a portable and retargetable compilation framework for both programming existing DL-optimized FPGAs and evaluating new DL-optimized FPGA architectures.

\end{abstract}



\maketitle

\section{Introduction} \label{sec:intro}

FPGA architectures increasingly incorporate domain-specific hardblocks to accelerate deep learning (DL) inference. These DL hardblocks target matrix multiplication, the dominant computation in many DL models, and can improve performance and energy efficiency relative to implementations using conventional FPGA resources. Examples include Altera AI Tensor Blocks~\cite{intel_ai_tensor_block}, the dot-product mode of AMD DSP58 blocks~\cite{dsp58}, the Achronix Machine Learning Processor block~\cite{achronix_speedster7t_mlp_ug088}, Tensor Slices~\cite{arora:tensor_slice:TRETS}, and the analog dot-product engines of AzureLily~\cite{azure_lily:2026}. These hardblocks differ in compute granularity, native dimensions, operand storage, and interfaces, so each requires its own approach to programming it.
FPGA designers currently have two approaches for implementing DL models on such FPGAs. ML-to-FPGA frameworks, such as hls4ml~\cite{hls4ml-Schulte:2025mai} and FINN~\cite{FINN:umuroglu:fpt2017}, generate designs from high-level models through HLS. HLS tools, such as Vitis HLS~\cite{amd_vitis_hls}, Catapult~\cite{catapult_hls}, map computations onto conventional FPGA resources, so these frameworks do not use custom hardblocks. Alternatively, a designer can write RTL that instantiates the hardblocks directly. This requires decomposing each computation to match the native dimensions of the hardblock, composing multiple instances, implementing control and data movement, and integrating it with the rest of the design. %
This process must be repeated for each layer in the DL network and each hardblock, making end-to-end implementation time-consuming and difficult to scale across models and architectures.

The same limitation affects FPGA architecture exploration. An architect who explores DL-optimized FPGA architectures models many points of the architecture design space, such as variants of a hardblock and of the fabric that contains it, in tools such as VTR~\cite{Elgammal:2025:TRETS:VTR-9}. Each point must be evaluated on workloads that exercise the hardblock. Existing benchmark suites, such as Koios~\cite{arora:koios:tcad} and Titan~\cite{murray:titan_bench:trets}, consist of fixed designs that target conventional FPGA resources. Evaluating a new hardblock therefore requires writing or modifying RTL for every benchmark to reorganize the computation and instantiate the new hardblocks, and repeating this work for every variant of the hardblock. This is extremely time-consuming, makes architecture exploration difficult, and is a common challenge faced by FPGA architects. %
As a result, studies of DL hardblocks have evaluated a small number of hand-adapted designs, such as 10 for the Tensor Slice~\cite{arora:tensor_slice:TRETS} and 6 for AzureLily~\cite{azure_lily:2026}.

To address these limitations, we propose an automated retargetable compilation framework, ATLAS, that translates high-level DL models to implementations on DL-optimized FPGAs without requiring manual RTL design or explicit hardblock instantiation by the end FPGA user or the FPGA architect.
ATLAS uses general matrix multiply (GEMM) as the interface between its frontend and backend, based on the observation that GEMM is both the dominant computation in DL layers and the operation that DL hardblocks implement.
The frontend, hls4ml-GEMM, extends hls4ml to lower \rev{fully connected (FC)}, convolution, and attention layers into GEMM function calls and is shared by any target FPGA, an existing FPGA device or a new FPGA architecture. The other layers stay as-is, expressed as efficient HLS templates from hls4ml.
The backend, a GEMM IP Generator, generates an RTL IP that instantiates the DL hardblocks available in the target FPGA, along with all necessary tiling, composition, and control logic. This IP is then integrated into the HLS design as a blackbox and fed to an HLS tool.
The end user of ATLAS, either an FPGA designer or an FPGA architect, provides a high-level DL model and obtains an RTL design with hardblock instances without manually writing any RTL.
This raises the productivity of the FPGA designer, who obtains designs that use the specialized hardblocks from a high-level model instead of hand-writing RTL for each one.
This in turn means faster adoption and easier migration to new devices.

Furthermore, ATLAS makes the life of an FPGA architect easier by eliminating one of the most challenging and laborious tasks, developing representative benchmarks and designs that utilize a new hardblock or its variants. ATLAS retargets applications to a new exploratory FPGA architecture with minimal effort, so the architect can focus on the more interesting parts, evaluating tradeoffs between the architectures.
In this paper, we make the following contributions\footnote{ATLAS, the MVE hardblock, and the FPGA architectures evaluated in this work are open source and available at \url{https://github.com/itsruthwik/atlas}.}:

\begin{itemize}
    \item \rev{We present ATLAS, a retargetable compilation framework that maps high-level DL models to FPGAs with DL hardblocks without manual RTL hardblock instantiation, exposing a flexible set of knobs to trade throughput, latency, and area across a wide design space.}
    \item \rev{We evaluate ATLAS on three architectures spanning the dot-product, matrix-vector, and matrix-matrix granularities, using the sum-of-products mode of modern DSP blocks from AMD and Altera, a matrix-vector hardblock we call the Matrix-Vector Engine (MVE), and the Tensor Slice \cite{arora:tensor_slice:TRETS}, respectively, against hls4ml and handwritten RTL. ATLAS improves efficiency over hls4ml by 2.1$\times$ to 7.8$\times$ across the three architectures on the full models and reaches 90\% of the efficiency of handwritten RTL at the effort of hls4ml.}
    \item \rev{We present a case study of FPGA architecture exploration, in which ATLAS generates the workloads needed to evaluate three variants of the MVE hardblock across six GEMM shapes, four ReuseFactors spanning ten fold configurations, and full DL models, a capability that fixed benchmark suites cannot provide.}

    \item We present a case study of programmability on an existing vendor DSP block, the AMD DSP58 in dot-product mode, where ATLAS places every GEMM on the dot-product mode in every configuration while the standard flow uses the mode in only some, and matches or exceeds the throughput of the FINN dataflow compiler using 2.8$\times$ to 3.4$\times$ fewer LUTs.
\end{itemize}

\section{Background and Related Work} \label{sec:related}

\textbf{GEMM and DL Hardblocks:} \label{sec:related:gemm_hardblocks}
GEMM captures the primary computation in several common DL layers such as FC layers, convolution layers, and attention layers.
Several FPGA architectures incorporate \emph{DL hardblocks} that accelerate GEMM or related matrix operations. Tensor Slices~\cite{arora:tensor_slice:TRETS} implement fixed-size systolic matrix multiplication and support multiple operand precisions. AzureLily~\cite{azure_lily:2026} uses analog dot-product engines based on RRAM crossbars. The Achronix Machine Learning Processor block~\cite{achronix_speedster7t_mlp_ug088} combines configurable multiplier arrays with local memory to support matrix-vector computation, while Altera AI Tensor Blocks~\cite{intel_ai_tensor_block} incorporate hardened dot-product units.
\rev{These hardblocks differ in compute granularity, native dimensions, and operand storage~\cite{Butros:DL_fpga_arch_survey:IEEE}. Programming them from DL models has relied on accelerators designed by hand for one block \cite{Boutros:2020:AI_Opt, HPIPE:stan:fpt2022}, or on vendor flows for one device family \cite{vitis_ai, amd_vitis_hls}. ATLAS instead maps DL computations onto hardblocks with different architectural properties through a common GEMM interface.}

\textbf{HLS Tools and Blackbox Support:}
\label{sec:related:hls}
Commercial HLS tools such as Catapult~\cite{catapult_hls} and Vitis HLS~\cite{amd_vitis_hls} support integrating external RTL modules as blackboxes. The designer provides a C/C++ function representing the operation, its RTL implementation, and scheduling metadata such as latency and initiation interval. Prior work~\cite{sunketa2026-RAW-hls} used this mechanism to expose custom FPGA hardblocks as schedulable C-level operators, allowing HLS to compose them with surrounding synthesized logic without compiler modification. However, the designer must manually identify the target computations, insert the corresponding function calls, and develop the RTL implementations and scheduling metadata. \rev{ATLAS automates these steps} by generating the GEMM calls and their corresponding target-specific GEMM IPs from a high-level DL model.

\begin{figure}
    \centering
    \includegraphics[width=0.75\linewidth]{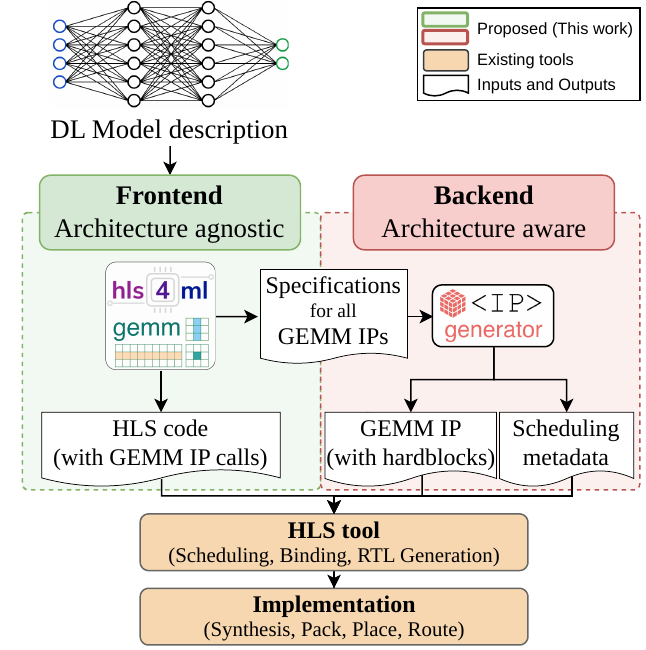}
    \caption{End-to-end compilation flow of ATLAS, combining the architecture-agnostic hls4ml-GEMM frontend with the architecture-aware IP generator backend.} %
    \label{fig:flow_overview}
    \vspace{-0.6 cm}
\end{figure}

\textbf{ML-to-FPGA Frameworks:} \label{sec:related:compilation}
ML-to-FPGA frameworks translate high-level model descriptions into hardware implementations.
hls4ml~\cite{hls4ml-Schulte:2025mai,hls4ml-Duarte:2018ite} and FINN~\cite{FINN:umuroglu:fpt2017} use layer-specific implementations to generate FPGA accelerators from neural-network models. DNNWeaver~\cite{dnnweaver:fccm16} generates parameterized accelerators for convolutional neural networks, while AutoSA~\cite{autosa:fpga21} generates systolic-array implementations from affine programs.
These frameworks generate accelerator implementations for their target architectures, but do not provide a general interface for mapping DL models onto user-defined DL hardblocks.
MLIR-based compilation frameworks use multi-level representations to support hardware generation and optimization. SODA-OPT~\cite{soda:Agostini:2022} identifies compute kernels and synthesizes accelerators through HLS. ScaleHLS~\cite{scalehls:Ye:DAC21,ye2022scalehls}, CIRCT~\cite{circt}, and Dynamatic~\cite{dynamatic:isfpga:2018} provide compiler infrastructure for hardware generation and optimization.
These frameworks primarily generate RTL implementations using conventional FPGA resources rather than mapping operations onto existing custom DL hardblocks.
\rev{Vendor flows map DL models onto specialized resources of supported devices. The Altera FPGA AI Suite~\cite{intel_fpga_ai_suite} targets AI Tensor Blocks~\cite{intel_ai_tensor_block}, and AMD's Vitis AI~\cite{vitis_ai} targets AMD devices. FINN~\cite{FINN:umuroglu:fpt2017} uses the dot-product mode of DSP58 blocks~\cite{dsp58} within its own dataflow accelerator architecture for AMD devices. These flows are tied to one vendor's devices and toolchains, so they do not port to other FPGA architectures and cannot be used to evaluate new ones.}
Together, these approaches leave a gap between high-level DL models and custom DL hardblocks. ATLAS addresses this gap by separating model-level lowering from target-specific hardblock mapping. We build the frontend on hls4ml as it provides model import, quantization, non-GEMM layers, and HLS code generation for multiple HLS tools.

\textbf{FPGA Architecture Exploration:} \label{sec:related:archexp}
FPGA architecture research evaluates multiple architectures with CAD flows such as VTR~\cite{Elgammal:2025:TRETS:VTR-9}, which models the logic blocks, hardblocks, and routing fabric described in an architecture file and maps benchmark circuits onto it. Benchmark suites such as Koios~\cite{arora:koios:tcad}, which focuses on DL designs, and Titan~\cite{murray:titan_bench:trets} consist of fixed RTL designs that target conventional FPGA resources, and Kratos~\cite{Kratos:FPL24} generates DL designs that likewise target only soft logic. To exercise a new hardblock, the designs must be rewritten by hand to instantiate it, and this work is repeated for every variant of the hardblock, making it very time-consuming. Studies of DL hardblocks therefore evaluate a small number of hand-adapted designs, for example 10 for the Tensor Slice~\cite{arora:tensor_slice:TRETS} and 6 for AzureLily~\cite{azure_lily:2026}.
ATLAS instead generates complete designs for architectures incorporating custom hardblocks directly from high-level DL models. The architect only needs to implement a backend IP generator for the hardblock, which requires substantially less effort than manually developing complete designs that exercise it.

\vspace{-0.4 cm}
\section{Proposed Compilation Framework} \label{sec:proposal}

\rev{Figure~\ref{fig:flow_overview} presents the ATLAS compilation flow. ATLAS accepts a high-level DL model and generates a hardware implementation that maps supported computations onto custom DL hardblocks. The flow consists of an architecture-agnostic frontend and an architecture-aware backend.}
\textbf{hls4ml-GEMM (frontend)} lowers supported \rev{FC}, convolution, and attention layers into architecture-agnostic GEMM calls while preserving the surrounding dataflow and non-GEMM operations.
\textbf{GEMM IP Generator (backend)} accepts the GEMM specifications from the frontend and produces target-specific RTL IPs using DL hardblocks. The generated IPs are incorporated into the complete HLS design flow through blackbox integration.
\rev{The frontend is the same for all targets, and supporting a new hardblock requires only a new backend.}

\subsection{GEMM Abstraction}
\label{sec:proposal:gemm_interface}

\rev{The boundary between the frontend and the backend is a contract over individual GEMM calls, summarized in Table~\ref{tab:gemm_spec}. For each supported layer, the frontend specifies a GEMM by its dimensions, precisions, interface, input mode, operand layout, and fold factors. It derives the dimensions, precisions, and input mode from the layer and the model definition, and takes the interface, operand layout, and fold factors from the user-specified hls4ml configuration. The backend realizes this specification on the target hardblock and handles every decision that depends on the hardblock, namely tiling, padding, composition, weight storage, precision conversion, control, and the interface to the HLS tool. The frontend output therefore contains no target-specific tiling, hardblock instances, or control logic.}
The backend uses explicit hardblock instantiations rather than expecting the HLS or synthesis tool to infer them.

\begin{table}[!t]
\centering
\caption{\rev{GEMM contract between the hls4ml-GEMM frontend and the GEMM IP Generator backend.}}
\label{tab:gemm_spec}
\small
\begin{tabular}{@{}c l l@{}}
\toprule
\multirow{3}{*}{\rotatebox[origin=c]{90}{\textbf{\rev{User}}}}
 & \rev{Interface}         & \rev{IO-stream or IO-parallel} \\
 & \rev{Operand layout}    & \rev{Row-major or column-major $\mathbf{A}$ and $\mathbf{B}$} \\
 & \rev{Fold factors}      & \rev{$f_M$, $f_K$, $f_N$, from the ReuseFactor} \\
\midrule
\multirow{4}{*}{\rotatebox[origin=c]{90}{\textbf{\rev{Derived}}}}
 & \rev{$M, N, K$}         & \rev{Arbitrary GEMM dimensions} \\
 & \rev{Precision}         & \rev{Fixed-point types of $\mathbf{A}$, $\mathbf{B}$, bias, and $\mathbf{C}$} \\
 & \rev{Input mode}        & \rev{Fixed-weight or dual-dynamic} \\
 & \rev{Constant operands} & \rev{Pre-packed $\mathbf{B}$ and bias (fixed-weight)} \\
\bottomrule
\end{tabular}
\vspace{-0.4 cm}
\end{table}

The \textit{Interface} parameter defines how data is delivered to the GEMM IP and follows the I/O type that the hls4ml configuration sets for the whole model. In IO-stream mode, activations arrive sequentially through a streaming interface. In IO-parallel mode, the operand matrix is exposed as an array. The backend generates the buffering and flow-control logic required by the selected interface.
The \textit{Input mode} parameter distinguishes fixed-weight GEMMs, used by \rev{FC} and convolution layers, from dual-dynamic GEMMs, used by attention score and context computations whose operands are generated at runtime. The frontend determines the input mode from the source layer, and the backend uses it to decide whether $\mathbf{B}$ is stored within the GEMM IP or loaded at runtime.
\rev{The \textit{Operand layout} parameter specifies whether the GEMM IP consumes each of $\mathbf{A}$ and $\mathbf{B}$ in row-major or column-major order. Like the ReuseFactor, it is a configuration option and can be set per layer. The frontend packs constant operands into the selected layout at compile time and inserts a transpose for a runtime operand only when the producing layer emits a different order, so the GEMM IP consumes the operands without reordering. Section~\ref{sec:proposal:frontend} describes the input mode and operand layout in more detail.}
\rev{The \textit{Fold factors} specify over how many passes the GEMM IP processes each of the $M$, $N$, and $K$ dimensions. The user either sets them explicitly for every dimension or lets them follow from the ReuseFactor of the layer.}

\subsection{Automatic Layer-to-GEMM Lowering}
\label{sec:proposal:frontend}

\rev{The baseline hls4ml flow~\cite{hls4ml-Schulte:2025mai} converts a high-level DL model into a graph of layer nodes, and its code generator emits behavioral C++ code for each node, which the HLS tool maps onto conventional FPGA resources. hls4ml-GEMM introduces GEMM as a node type in this graph. When the user selects the GEMM strategy in the hls4ml configuration, a set of graph transformations rewrites each supported layer into GEMM nodes, together with any supporting nodes the lowering requires, such as im2col, transpose, split, and merge nodes. Each GEMM node carries the specification in Table~\ref{tab:gemm_spec}. The code generator then emits each GEMM node as a call to a GEMM IP, and generates all other nodes, such as activations, softmax, and normalization, similar to the baseline.}

\textbf{Layer Replacement:}
An FC layer is rewritten into a single GEMM node, with $K$ input features and $N$ output features. A convolution is rewritten into an im2col node, which forms one $K$-wide activation row per output position, followed by a GEMM node, with $M$ equal to the number of output positions and $N$ equal to the number of filters. In IO-stream mode, these rows are produced on the fly, so the full activation matrix is never materialized. The matrix-multiplications in attention layers also map to GEMM nodes using additional transformations described in Section~\ref{sec:proposal:attention}.

\textbf{\rev{Operand Layout:}}
\rev{Depending on the target FPGA hardblock architecture, GEMM IPs can differ in the order in which they consume the operands, either by column-major or row-major format. For example, the Tensor Slice block used in this work accepts operand A in row-major format and operand B in column-major format; a different implementation of a similar hardblock may accept operand A in column-major format and operand B in row-major format.
The frontend, therefore, exposes this operand layout as part of the user-specified configuration. For constant operands (weights), the frontend reorders and packs the weights into the selected layout at compile time, so no reordering hardware is generated. For runtime operands (activations), the frontend inserts explicit transpose nodes only where the tensor order produced by the preceding layer differs from the required layout. The backend consumes the operands in the layout it receives and does not reorder them.}

\begin{figure}[t]
    \centering
    \includegraphics[width=0.9\columnwidth]{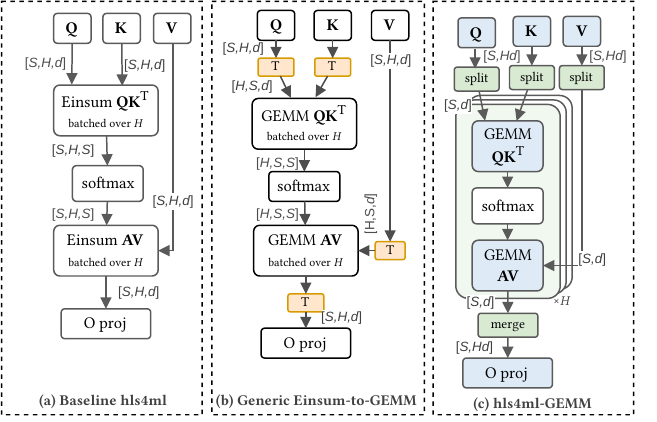}
    \caption{Lowering of one multi-head attention, with sequence length $S$, $H$ heads, and head size $d$. (a) hls4ml uses Einsum nodes batched over H. (b) A generic Einsum-to-GEMM lowering with heads as a batch dimension, that requires four whole-tensor reorders (T). (c) hls4ml-GEMM splits the block by head and avoids tensor reorders.}
    \label{fig:attn_lowering}
    \vspace{-0.7cm}
\end{figure}

\textbf{\rev{Attention Transformation:}}
\label{sec:proposal:attention}
\rev{Attention differs from FC and convolution layers in two ways.} First, its score and context computations multiply two operands that are both generated at runtime. Second, these tensors are three-dimensional, with sequence, head, and feature dimensions, and each head performs an independent matrix product. hls4ml expresses such computations as Einsum operations, which are general tensor contractions. Any such contraction can be written in the batched matrix-product form:

\begin{equation}
\mathbf{O}[b, m, n] = \sum_{k} \mathbf{X}[b, m, k]\; \mathbf{Y}[b, k, n]
\label{eq:einsum_gemm}
\end{equation}

\rev{These Einsum nodes can be mapped onto GEMMs by classifying each tensor dimension according to its role in Equation~\ref{eq:einsum_gemm}. A contracted dimension $k$ appears in both inputs but not in the output and becomes the GEMM dimension $K$. A free dimension appears in one input and in the output, and becomes $M$ if it belongs to $\mathbf{X}$ ($m$) or $N$ if it belongs to $\mathbf{Y}$ ($n$). A batch dimension $b$ appears in both inputs and in the output, and each of its values corresponds to an independent GEMM. }
\rev{In the baseline hls4ml flow (Figure~\ref{fig:attn_lowering}a), the projected $\mathbf{Q}$, $\mathbf{K}$, and $\mathbf{V}$ tensors have the shape $[S, H, d]$. The head dimension is the batch index $b$, but it lies between the sequence and feature dimensions rather than in front. The generic lowering would therefore require four whole-tensor reorders (transpose nodes) per attention block, as shown in Figure~\ref{fig:attn_lowering}b: three nodes that move the head dimension to the front of $\mathbf{Q}$, $\mathbf{K}$, and $\mathbf{V}$, and one that moves it back for the output. Within a streaming dataflow, however, a transpose that reorders data across rows must buffer an entire tensor before it can produce its first output.}

\rev{Instead, hls4ml-GEMM recognizes the attention pattern and splits it by head (Figure~\ref{fig:attn_lowering}c). Each row of a projection output stores the $H$ heads in consecutive slices of length $d$, so the frontend treats the projection as an $[S, Hd]$ matrix and divides each row into $H$ parts. This split produces $H$ per-head matrices of shape $[S, d]$ without any buffer or reorder.}
Each head $h$ then computes $\mathbf{Q} (\mathbf{K})^{\mathsf{T}}$, $\mathrm{softmax}(\mathbf{S})$, and $\mathbf{A}\mathbf{V}$
without a batch index, and a merge node concatenates the per-head outputs for the output projection.
The result is an attention block in which every matrix product is an ordinary GEMM node, without whole-tensor reorders and without attention-specific logic in the backend.
\rev{Through these transformations, the frontend reduces every supported layer to GEMM nodes that carry the specification in Table~\ref{tab:gemm_spec}. The lowered design contains no target-specific tiling, hardblock instances, or control logic, so the same frontend output can be passed to any backend target.}

\vspace{-0.2 cm}
\subsection{Automatic GEMM-to-Hardblock Realization}
\label{sec:proposal:backend}

\begin{figure}
    \centering
    \includegraphics[width=0.70\columnwidth]{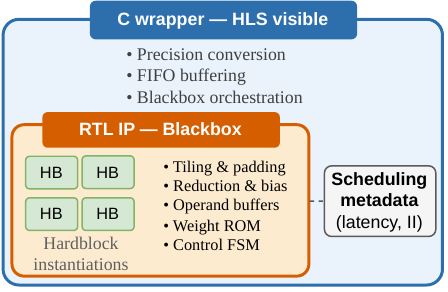}
    \caption{GEMM IP structure: The HLS-visible C wrapper exposes the RTL IP to the HLS tool as a blackbox with its scheduling metadata.}
    \label{fig:gemm_ip_structure}
    \vspace{-0.6 cm}
\end{figure}

The GEMM IP Generator is the architecture-aware backend of the framework. It accepts the GEMM specification described in Table~\ref{tab:gemm_spec} and produces an IP package that consists of an HLS-visible C++ wrapper, which matches the function call emitted by hls4ml-GEMM, and an RTL implementation containing hardblock instances that is integrated into the HLS flow through the RTL blackbox mechanism. The C++ wrapper exposes the interface and scheduling metadata required by the HLS tool. The RTL instantiates one or more hardblocks and implements the target-specific tiling, buffering, accumulation, and control logic. This boundary hides the cycle-level implementation from the frontend while allowing the backend to express the protocols and composition required by each target hardblock.
Figure~\ref{fig:gemm_ip_structure} illustrates this organization. The generator consists of a shared component that implements the hls4ml-facing interface and a separate RTL generator for each target hardblock. Supporting a new hardblock therefore requires only a new target generator, without changes to the frontend.

\textbf{Hardblock Composition:}
The GEMM IP Generator builds a GEMM of arbitrary size from a given hardblock. %
We consider hardblocks of three different compute granularities. A hardblock that computes a $k$-element dot product multiplies a $1 \times k$ row segment of $\mathbf{A}$ by a $k \times 1$ column segment of $\mathbf{B}$, a hardblock that computes a $k \times n$ matrix-vector product multiplies a $1 \times k$ row segment of $\mathbf{A}$ by a $k \times n$ tile of $\mathbf{B}$, and a hardblock that computes an $m \times k \times n$ matrix-matrix product multiplies an $m \times k$ tile of $\mathbf{A}$ by a $k \times n$ tile of $\mathbf{B}$.
To compute a larger GEMM of size $M \times K \times N$, the generator first forms a chain from multiple hardblocks that together cover the reduction dimension $K$.
One chain produces one output for a dot-product hardblock, $n$ output columns for a matrix-vector hardblock, and an $m \times n$ output tile for a matrix-matrix hardblock.
Hardblocks with a partial-sum cascade are connected through their cascade paths, so the reduction over $K$ utilizes the accumulators within these blocks. For hardblocks without such a path, the generator creates an adder tree in the fabric to reduce along $K$.
A copy is a set of parallel chains placed along $N$ that covers the output columns of the GEMM. Each row of $\mathbf{A}$ is broadcast to all chains of the copy.
Each GEMM consists of multiple copies along $M$, each processing different rows of $\mathbf{A}$.

Built this way, the structure is fully unrolled.
The generator can also fold a dimension, reusing the same instances over multiple passes. The fold factors $f_M$, $f_K$, and $f_N$ set the number of passes along each dimension, so the numbers of instances in space become $m_s = \lceil M/(m f_M) \rceil$ copies, $n_s = \lceil N/(n f_N) \rceil$ chains per copy, and $k_s = \lceil K/(k f_K) \rceil$ hardblocks per chain. A fold factor of 1 corresponds to full unrolling.
Folding $M$ by $f_M$ uses $m_s$ copies, each of which processes $m$ rows of $\mathbf{A}$ per pass over $f_M$ passes. For the dot-product and matrix-vector hardblocks in a streaming dataflow, $f_M$ equals $M$ by default, so a single copy processes one row of $\mathbf{A}$ per pass, in the order in which the rows arrive. Folding $N$ by $f_N$ uses $n_s$ chains per copy, and takes $f_N$ passes. Folding $K$ by $f_K$ uses chains of $k_s$ hardblocks, and each output accumulates over $f_K$ passes. In total, a GEMM takes $f_M \times f_K \times f_N$ passes through $m_s \times k_s \times n_s$ hardblocks, so folding reduces the number of hardblocks and the throughput by the same factor. The user either sets the fold factors for every dimension or lets them follow from the ReuseFactor of the layer (Section~\ref{sec:proposal:gemm_interface}).
When a dimension is not a multiple of the native size, the generator pads the operands with zeros. Padding along $K$ adds zeros to the sum and does not change the result, and padding along $M$ and $N$ produces additional results that are discarded. A control FSM in the wrapper sequences the passes, enables accumulation after the first pass of each output, and marks the valid outputs. By handling tiling, padding, and control internally, the generator hides the fixed geometry of the hardblock from the frontend, which emits GEMMs of any size.

\textbf{Operand Storage and Precision:}
\label{sec:proposal:operands}
\rev{For fixed-weight GEMMs, the generator stores the constant operand $\mathbf{B}$ within the RTL module. It instantiates a ROM initialized with the pre-packed weights and partitions it into banks that follow the selected tiling and fold factors. Each bank supplies the weight tile that one group of hardblocks consumes in each pass, so all hardblocks receive their weights in parallel. Targets whose hardblocks store weights internally, such as the MVE, initialize the hardblock memories instead (Section~\ref{sec:proposal:cmvu}). For dual-operand GEMMs, both operands arrive at runtime through the GEMM IP interface, and the wrapper delivers $\mathbf{B}$ to the hardblocks in the same tiled order.}

\rev{The GEMM IP Generator also converts between the fixed-point precisions required by the frontend and the native operand precision of the hardblock. Hardblocks typically support a fixed set of operand precisions (for example, INT8 or INT16), whereas the frontend might require a diverse range of precisions.
hls4ml specifies the precision of each GEMM input and the required precision of the GEMM output. The generator sign- or zero-extends narrower operands to the native operand width, invokes the hardblock computation, and converts the result to the output precision required by hls4ml. This decouples the frontend's precision requirements from the fixed capabilities of hardblocks. Bias values are compile-time constants and are either handled by the hardblock when it supports bias addition, or by the wrapper.}

\textbf{Dot-Product:}
\label{sec:proposal:xilinx_dot_product}
\rev{We demonstrate the dot-product granularity using the 4-element sum-of-products (SOP) mode of the DSP blocks in the 22nm VTR architecture of~\cite{arora:koios:tcad}, which is similar to the corresponding mode of Altera Agilex DSP blocks. In this mode, a block computes a dot product of four pairs of 8-bit integer operands per cycle and adds a 64-bit partial sum from the preceding block, received through a dedicated cascade input. Its output drives the cascade input of the next block, and its output register can accumulate results over successive cycles. The HLS and synthesis flow used in this work maps behavioral multiplications onto these blocks only as independent multipliers, so it uses neither the SOP mode nor the cascade.}
\rev{The GEMM IP Generator instantiates the blocks in SOP mode directly. It forms a cascade chain of $\lceil K/(4 f_K) \rceil$ blocks that computes the dot product of one row of $\mathbf{A}$ and one column of $\mathbf{B}$, so the reduction over $K$ requires no adders in soft logic. When $K$ is folded, the last block of the chain accumulates the chain output over the $f_K$ passes, and the generator disables accumulation on the first pass of each output element. The chains are then replicated along $N$ and $M$ as described above.}

\begin{figure}[t]
    \centering
    \includegraphics[width=\columnwidth]{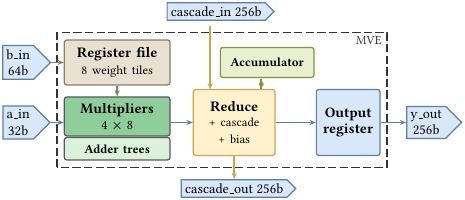}
    \caption{\rev{Datapath of the MVE.}}
    \label{fig:cmvu}
    \vspace{-0.5 cm}
\end{figure}

\textbf{Matrix-Vector:}
\label{sec:proposal:cmvu}
\rev{We demonstrate the matrix-vector granularity using the Matrix-Vector Engine (MVE),%
a new custom hardblock that we create and add to a VTR architecture. The MVE is inspired by the Altera AI Tensor Block~\cite{intel_ai_tensor_block} and the Achronix Machine Learning Processor block~\cite{achronix_speedster7t_mlp_ug088}, which can store operands within the block. In each cycle, the MVE computes 8 parallel 4-element dot products of INT8 operands, one for each of 8 output columns, between a 4-element segment of an activation row and the columns of a $4 \times 8$ weight tile. Adjacent MVEs are connected by a dedicated cascade path that carries partial sums along $K$, and the MVE also supports bias addition.
Each MVE block contains a 2\,Kb register file that stores multiple weight tiles. For fixed-weight GEMMs, the GEMM IP Generator initializes these register files with the pre-packed weights at configuration time, so no weight ROM is built in the fabric. For dual-dynamic GEMMs, the wrapper loads the runtime operand into the register files once per invocation. Figure~\ref{fig:cmvu} shows the datapath of the MVE.}
\rev{The GEMM IP Generator arranges MVEs as cascade chains along $K$, with one chain for each group of 8 output columns along $N$. Each activation row is broadcast to all chains, and the last MVE in each chain accumulates the result and adds the bias. The generator supports folding along $K$ and $N$, individually or in combination. When a dimension is folded, each MVE stores several weight tiles in its register file and processes them over successive passes. The chains are then replicated along $M$ as described above.}

\textbf{Matrix-Matrix:}
\label{sec:proposal:matrix}
\rev{We demonstrate the matrix-matrix granularity using the Tensor Slice~\cite{arora:tensor_slice:TRETS}. In its 8-bit integer mode, the Tensor Slice operates as an $8 \times 8$ output-stationary systolic array. Each processing element holds one element of an $8 \times 8$ output tile of $\mathbf{C}$ and accumulates its partial products across $K$ internally. The Tensor Slice does not retain operands between invocations, so both operands are streamed into it. Adjacent Tensor Slices forward activations horizontally and weights vertically, so each row of instances shares an activation stream and each column shares a weight stream.}
\rev{The GEMM IP Generator arranges Tensor Slices in a grid over the $M \times N$ output tiles and can partition $K$ across additional instances. When $K$ is folded, each Tensor Slice continues to accumulate across the passes and commits its result after the final pass. When $K$ is unrolled, because Tensor Slices do not pass partial sums to each other, the generator sums the partial products of the $K$ partitions using an adder tree in the fabric. }
\rev{The invalid outputs of padded tiles are masked using the validity masks of the Tensor Slice.}

\rev{Across all three targets, the GEMM IP exposes the same C++ interface to the HLS tool, and only the RTL inside the blackbox differs. For a given configuration, the frontend output is therefore the same for every target, and retargeting a model to a different hardblock requires only selecting a different backend target in the configuration. Supporting a new hardblock requires a backend developer to write one new target generator that specifies the native dimensions of the hardblock, its composition and cascade rules, its weight storage, and its control. The frontend, the shared parts of the backend, and the models remain unchanged.}

\vspace{-0.2 cm}
\section{\rev{Evaluation}} \label{sec:results}

We evaluate whether ATLAS automatically targets DL hardblocks of three compute granularities, namely dot product, matrix-vector, and matrix-matrix.
We compare the generated designs with the two paths available today for such FPGAs. The first is standard hls4ml, which takes the same input as ATLAS. It implements GEMMs in conventional FPGA resources, using neither the SOP4 mode of the DSP blocks nor the MVE and Tensor Slice hardblocks. The second is handwritten Verilog, which implements the GEMMs on the same hardblocks as ATLAS and the non-GEMM layers in RTL instead of HLS.
\rev{Our evaluation asks four questions. First, does ATLAS exploit these hardblocks, placing the GEMMs of each layer onto them as expected?
Second, does this turn the architectural benefit of the hardblocks into higher efficiency than the baseline flow that leaves them unused?
Third, how close does the generated design come to a handwritten RTL design on the same hardblocks, and how much overhead does the HLS flow add?
Fourth, what does it cost to support a new hardblock?
Our intention is not to compare the three architectures against one another, since each is only a vehicle to exercise a different compute granularity. On each architecture, the comparison of interest is between the flows.}

\subsection{\rev{Experimental Setup}}
\label{sec:method}

All the designs reported use the io\_stream interface and a ReuseFactor of 1. Baseline hls4ml uses the latency strategy, while the ATLAS flow uses the hardblock-based GEMM IPs for FC, convolution, and attention layers and the same latency strategy as the baseline for all other layers such as activations.
For each benchmark and architecture, the RTL design uses the same fold factors, number of hardblocks, and mapping strategy as ATLAS, so the comparison isolates the impact of HLS and automation. All designs are verified against the quantized high-level model in RTL simulation.

\subsubsection{\rev{FPGA Architectures:}} \label{sec:method:arch}

The dot-product architecture is the 22nm VTR architecture of~\cite{arora:koios:tcad}, whose DSP blocks support the SOP4 mode (Section~\ref{sec:proposal:xilinx_dot_product}). The matrix-vector and matrix-matrix architectures have columns of MVEs or Tensor Slices, respectively, spaced four columns apart in the center of the device. We synthesize the MVE and the Tensor Slice with Synopsys Design Compiler, implement them with Cadence Innovus using the FreePDK 45nm library, scale their area and delay to 22nm using the equations of~\cite{STILLMAKER201774}, and set the resulting tile areas and delays in the architecture files. The total logic areas of the three architectures are within 0.5\% of each other, so the number of each block type differs between them. The SOP4 architecture holds 980 DSP blocks, the MVE architecture 1,120 MVE blocks, and the Tensor Slice architecture 805 Tensor Slices.
We use Catapult 2026.1~\cite{catapult_hls} for HLS and VTR 9~\cite{Elgammal:2025:TRETS:VTR-9} for implementation.

\begin{table}[!t]
\centering
\caption{\rev{Benchmarks. Layer-level benchmarks isolate one GEMM-based layer type. Full models combine multiple layer types.}}
\label{tab:benchmarks}
\footnotesize
\setlength{\tabcolsep}{2.5pt}
\begin{tabular}{@{}c l >{\raggedright\arraybackslash}p{4.4cm} r@{}}
\toprule
& \textbf{Name} & \textbf{Configuration} & \textbf{MACs} \\
\midrule
\multirow{4}{*}{\rotatebox[origin=c]{90}{Layers}} & FC & \rev{$64{\to}16$ ($M{=}1$)} & 1{,}024 \\
 & Conv1D & 16 filters, kernel 2, input $48{\times}16$ & 24{,}064 \\
 & Conv2D & 16 filters, $3{\times}3$, input $10{\times}10{\times}8$ & 73{,}728 \\
 & Attention & 1 head, 12 tokens, $d = 24$ & 34{,}560 \\
\midrule
\multirow{3}{*}{\rotatebox[origin=c]{90}{Models}} & MLP & \rev{FC} $64{\to}32{\to}16{\to}8$ \rev{($M{=}1$)} & 2{,}688 \\
 & CNN & 2 conv $3{\times}3$ (4, 8 filters), input $12{\times}12{\times}4$, pool, \rev{FC} $8{\to}6$ & 32{,}880 \\
 & Transformer & 2 heads, 16 tokens, $d = 16$, FFN $16{\to}32{\to}16$ & 40{,}960 \\
\bottomrule
\end{tabular}
\vspace{-0.4 cm}
\end{table}

\subsubsection{Benchmarks:}
\label{sec:method:benchmarks}

We evaluate ATLAS on the benchmarks listed in Table~\ref{tab:benchmarks}. The layer-level benchmarks, an FC layer, a 1D and a 2D convolution, and a single-head attention layer, each isolate one layer type that the frontend maps onto GEMM IPs, so their results isolate the impact of the changes this work introduces over the baseline hls4ml flow.
The full models, an MLP, a CNN, and a Transformer, combine these layers with non-GEMM layers and test whether the results carry over to complete networks. All designs use 8-bit activations, weights, and biases, with uniform random distribution for weights.
Although our benchmarks are small, ATLAS itself does not depend on model size.
When a workload exceeds the hardblocks available on the fabric, folding over the ReuseFactor maps it onto fewer hardblocks over more cycles, as the sweeps of Section~\ref{sec:archexp} show.

\subsubsection{Metrics:}
\label{sec:method:metrics}

We report five QoR metrics, namely area, latency, throughput, $F_{\max}$, and efficiency. Area is the total logic area that VTR reports for a design, in mm$^2$.
We measure latency and throughput in RTL simulation. Latency is the number of cycles from the first input to the last output of an inference. The steady-state interval $\mathit{II}$ is the number of cycles between consecutive outputs once the pipeline is full. $F_{\max}$ is the maximum operating frequency reported by VTR, averaged over three seeds. Throughput is $F_{\max} / \mathit{II}$, in inferences per second. Efficiency is $\text{MACs} \cdot F_{\max} / (\mathit{II} \cdot \text{Area})$, where MACs is the number of multiply-accumulate operations per inference, reported in GMAC/s/mm$^2$.

\vspace{-0.2 cm}
\subsection{\rev{Layer-Level Benchmarks}}
\label{sec:results:layers}

\begin{figure*}[t]
    \centering
    \includegraphics[width=0.95\textwidth]{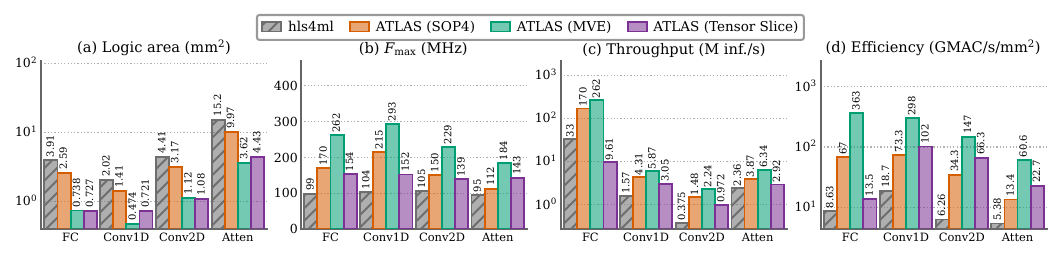}
    \caption{\rev{(a) Logic area, (b) $F_{\max}$, (c) steady-state throughput, $F_{\max}/\mathit{II}$, in millions of inferences per second, and (d) efficiency of the layer-level benchmarks for hls4ml and for ATLAS on the SOP4, MVE, and Tensor Slice architectures. Panels (a), (c), and (d) use a logarithmic scale.}}
    \label{fig:rf1_layers}
    \vspace{-0.3cm}
\end{figure*}

\begin{table*}[!t]
\centering
\caption{\rev{Quality of results of the full models for hls4ml, ATLAS, and handwritten RTL on the SOP4, MVE, and Tensor Slice architectures. CLB, MEM, DSP, and HB are block counts (HB is hardblocks); Area is in mm$^2$, $F_{\max}$ in MHz, Lat (latency) in cycles, Ef (efficiency) in GMAC/s/mm$^2$, and CAD (total HLS and VTR runtime) in minutes. For handwritten RTL, which has no HLS step, CAD is the VTR runtime only.}}
\label{tab:qor}
\footnotesize
\setlength{\tabcolsep}{2.5pt}
\resizebox{\textwidth}{!}{%
\begin{tabular}{@{}c l *{9}{r} | *{9}{r} | *{9}{r}@{}}
\toprule
& & \multicolumn{9}{c}{hls4ml} & \multicolumn{9}{c}{\textbf{\rev{ATLAS}}} & \multicolumn{9}{c}{RTL} \\
\cmidrule(lr){3-11}\cmidrule(lr){12-20}\cmidrule(lr){21-29}
& \textbf{Design} & CLB & MEM & DSP & HB & Area & $F_{\max}$ & Lat & \textbf{Ef} & CAD & CLB & MEM & DSP & HB & Area & $F_{\max}$ & Lat & \textbf{Ef} & CAD & CLB & MEM & DSP & HB & Area & $F_{\max}$ & Lat & \textbf{Ef} & CAD \\
\midrule
\multirow{4}{*}{\rotatebox[origin=c]{90}{SOP4}} & MLP & 6{,}886 & 0 & 181 & -- & 8.06 & 96 & 44 & \textbf{10.7} & 46.0 & 1{,}437 & 0 & 672 & -- & 7.13 & 101 & 49 & \textbf{12.7} & 7.9 & 1{,}297 & 0 & 672 & -- & 7.00 & 107 & 49 & \textbf{13.7} & 6.8 \\
 & CNN & 1{,}679 & 2 & 39 & -- & 1.93 & 111 & 348 & \textbf{6.5} & 8.2 & 799 & 0 & 120 & -- & 1.79 & 200 & 192 & \textbf{25.2} & 5.7 & 663 & 0 & 120 & -- & 1.66 & 197 & 190 & \textbf{27.1} & 4.0 \\
 & Trans. & 9{,}071 & 22 & 122 & -- & 9.72 & 110 & 243 & \textbf{6.0} & 101.6 & 5{,}283 & 15 & 656 & -- & 10.70 & 122 & 140 & \textbf{13.8} & 50.6 & 4{,}553 & 15 & 656 & -- & 10.01 & 134 & 140 & \textbf{16.2} & 36.3 \\
\cmidrule(l){2-29}
 & \textit{Geomean} & -- & -- & -- & -- & -- & 106 & -- & \textbf{7.5} & 33.8 & -- & -- & -- & -- & -- & 135 & -- & \textbf{16.4} & 13.2 & -- & -- & -- & -- & -- & 141 & -- & \textbf{18.2} & 9.9 \\
\midrule
\multirow{4}{*}{\rotatebox[origin=c]{90}{MVE}} & MLP & 6{,}886 & 0 & 181 & 0 & 8.06 & 96 & 44 & \textbf{10.7} & 46.0 & 1{,}130 & 0 & 0 & 84 & 2.07 & 211 & 62 & \textbf{91.1} & 7.0 & 981 & 0 & 0 & 84 & 1.93 & 212 & 62 & \textbf{98.1} & 5.0 \\
 & CNN & 1{,}679 & 2 & 39 & 0 & 1.93 & 111 & 348 & \textbf{6.5} & 8.2 & 753 & 0 & 0 & 20 & 0.95 & 225 & 201 & \textbf{53.2} & 5.6 & 611 & 0 & 0 & 20 & 0.82 & 229 & 199 & \textbf{63.9} & 3.3 \\
 & Trans. & 9{,}071 & 22 & 122 & 0 & 9.72 & 110 & 243 & \textbf{6.0} & 101.6 & 4{,}004 & 15 & 16 & 80 & 4.95 & 170 & 165 & \textbf{41.3} & 31.5 & 3{,}224 & 15 & 16 & 80 & 4.21 & 162 & 165 & \textbf{46.4} & 17.6 \\
\cmidrule(l){2-29}
 & \textit{Geomean} & -- & -- & -- & -- & -- & 106 & -- & \textbf{7.5} & 33.8 & -- & -- & -- & -- & -- & 200 & -- & \textbf{58.5} & 10.8 & -- & -- & -- & -- & -- & 199 & -- & \textbf{66.3} & 6.7 \\
\midrule
\multirow{4}{*}{\rotatebox[origin=c]{90}{Tensor Slice}} & MLP & 6{,}886 & 0 & 181 & 0 & 8.06 & 96 & 44 & \textbf{10.7} & 46.0 & 1{,}220 & 24 & 0 & 42 & 1.98 & 140 & 95 & \textbf{5.9} & 5.2 & 1{,}111 & 24 & 0 & 42 & 1.87 & 141 & 95 & \textbf{6.3} & 4.0 \\
 & CNN & 1{,}679 & 2 & 39 & 0 & 1.93 & 111 & 348 & \textbf{6.5} & 8.2 & 825 & 17 & 0 & 11 & 1.05 & 175 & 214 & \textbf{37.8} & 5.5 & 758 & 17 & 0 & 11 & 0.98 & 180 & 212 & \textbf{41.9} & 3.5 \\
 & Trans. & 9{,}071 & 22 & 122 & 0 & 9.72 & 110 & 243 & \textbf{6.0} & 101.6 & 5{,}249 & 56 & 16 & 80 & 6.72 & 134 & 273 & \textbf{24.1} & 41.6 & 4{,}461 & 56 & 16 & 80 & 5.97 & 135 & 271 & \textbf{27.3} & 30.0 \\
\cmidrule(l){2-29}
 & \textit{Geomean} & -- & -- & -- & -- & -- & 106 & -- & \textbf{7.5} & 33.8 & -- & -- & -- & -- & -- & 149 & -- & \textbf{17.5} & 10.6 & -- & -- & -- & -- & -- & 151 & -- & \textbf{19.3} & 7.5 \\
\bottomrule
\end{tabular}%
}
\vspace{-0.2 cm}
\end{table*}

Figure~\ref{fig:rf1_layers} compares hls4ml and ATLAS on the layer-level benchmarks, which answers the first two questions.
On the first, ATLAS maps every layer onto the hardblocks of all three architectures, so it exploits each hardblock as expected.
On the second, ATLAS is more efficient than hls4ml on every layer and architecture, by a geomean of 4.4$\times$ on the SOP4 architecture, 21.9$\times$ on the MVE architecture, and 4.3$\times$ on the Tensor Slice architecture (Figure~\ref{fig:rf1_layers}d), so the architectural benefit of the hardblocks reaches the generated design.
The gain comes from both area and $F_{\max}$.
ATLAS uses 1.4$\times$ to 5.4$\times$ less logic area than hls4ml and reaches a higher $F_{\max}$ on every layer. The baseline flow uses CLBs and DSPs for computation, whereas the ATLAS flow uses the specialized hardblocks, which offer more compute per unit area. This also reduces the pressure on global routing, which raises $F_{\max}$.
The gain is largest on the MVE architecture, where a hardblock computes 32 MACs in a small tile combined with a local register file that also stores weights for FC, conv, and attention's projections.
The gain is smallest on the FC layer for the Tensor Slice architecture, for two reasons. The Tensor Slice is a systolic array sized for an $8 \times 8 \times 8$ GEMM, so an FC layer with $M = 1$ utilizes only one eighth of the hardblock while still paying its full area cost. Tensor Slice also takes several cycles per computation. The whole weight matrix must be fed, one column per cycle, before the next input row can begin, and this takes 16 cycles for this FC layer with $N = 16$, so the design accepts a new input only every 16 cycles, reducing its throughput.
On the SOP4 architecture, both flows use the same DSP blocks, so the gain comes from how the flow uses them. hls4ml uses each DSP block as an independent multiplier and builds its adder trees in CLBs, whereas ATLAS runs its DSP blocks in the SOP mode and accumulates partial sums through the cascade paths.

\vspace{-0.2 cm}

\subsection{\rev{Full Models}}
\label{sec:results:models}

Table~\ref{tab:qor} compares the three flows on the full models, which answers the third question. With the same high-level model as input, ATLAS improves geomean efficiency over hls4ml by 2.1$\times$, 7.8$\times$, and 2.4$\times$ on the SOP4, MVE, and Tensor Slice architectures, and reaches \rev{90\%, 88\%, and 91\%} of the efficiency of handwritten RTL, which uses the same hardblocks but is designed by hand for every model.
On the MLP, every GEMM has a single row. The Tensor Slice is therefore inefficient for the same reasons as on the FC layer. It uses one eighth of the hardblock at full area cost, and its interval is set by feeding $N$, so ATLAS reaches only 0.6$\times$ the efficiency of hls4ml.
On the SOP4 and MVE architectures, hls4ml and ATLAS flows achieve the same interval, so throughput is equal and the gain comes from area: hls4ml builds the multiply-accumulates in soft logic, whereas ATLAS packs them into the hardblocks, which is 1.2$\times$ more efficient on SOP4 and 8.5$\times$ on the MVE. The MVE gains most because it holds the weights in its internal register file, which removes both soft-logic area and routing that baseline pays to store and feed weights to the multipliers.
On the CNN, ATLAS performs better on every architecture (3.9$\times$, 8.2$\times$, and 5.8$\times$).
ATLAS lowers each convolution to a GEMM through im2col and streams the $12 \times 12$ input feature map one pixel per cycle, reaching an interval of 146 cycles. hls4ml instead uses a line-buffer streaming convolution that refills its pipeline on each image row, so it accepts a new input only every 289 cycles, and ATLAS therefore gains on both throughput and area.
For Transformer, ATLAS is more efficient than hls4ml on all three architectures. Here, the interval is set by the softmax layer, which is identical in both flows, so the gain comes mostly from area. All three hardblocks handle the projections, score, and context products more efficiently than the baseline and use less area. The MVE gains the most by holding the FFN weights in its register file, while the dot-product granularity of SOP4 gains the least.
\rev{Compared with handwritten RTL, ATLAS reaches between 83\% (CNN on the MVE architecture) and 94\% (MLP on the Tensor Slice architecture) of the efficiency across designs.}
The gap comes from soft logic. On every model and architecture, ATLAS uses the same number of hardblocks, DSP blocks, and BRAMs as the RTL design, and both designs accept a new input at the same interval and have latency within two cycles.
\rev{ATLAS uses 1.09$\times$ to 1.24$\times$ the CLBs of RTL, which increases its logic area by 2\% to 18\%, and its geomean $F_{\max}$ is within 5\% of RTL on every architecture.}
\rev{The same reduction in soft logic also lowers CAD time. ATLAS compiles each model faster than hls4ml, by a geomean of 2.6$\times$ to 3.2$\times$ across the three architectures (Table~\ref{tab:qor}), because the blackbox IP removes the GEMM from HLS synthesis and the hardblocks leave far less logic for VTR to synthesize, pack, place, and route. Handwritten RTL skips the HLS step, so its CAD time is lower, but the overhead of the ATLAS flow over RTL is small, at 1.3$\times$ to 1.6$\times$ the CAD time, and ATLAS requires none of the manual design effort of RTL.}

\rev{ATLAS reaches RTL efficiency with the effort of hls4ml. Every design point in this section for hls4ml and ATLAS differs only in its configuration knobs, whereas each RTL design is written and verified by hand, including its non-GEMM layers and the dataflow between layers.}
\rev{We do not attribute this efficiency to the ATLAS flow itself. The benefit is inherent to the hardblocks and the architecture, and ATLAS lets the user extract it automatically from a high-level model. For the same reason, a weak hardblock would yield a weak result, and the generated design could then be less efficient than the soft-logic baseline.}

\vspace{-0.2 cm}
\subsection{\rev{Retargeting Cost}}
\label{sec:results:productivity}

\rev{On the fourth question, supporting a new hardblock requires one backend target and no changes to the frontend. Implementing the SOP4 target added about 1{,}000 to 1{,}200 lines for the wrapper datapath, the hardblock-grid geometry, and the control, and reused about 3{,}300 lines of an existing target. Adding the MVE-8 and MVE-16 variants required about 500 lines of variant-specific changes to the datapath, such as its reduction width, pipeline latency, and port widths. Outside the generator, each target adds 10 to 20 lines to the flow scripts. The frontend was unchanged for every target in this paper, including the MVE variants of Section~\ref{sec:archexp} and the DSP58 target of Section~\ref{sec:casestudy:commercial}.}

\vspace{-0.2 cm}
\section{Case Study I: Architecture Exploration}
\label{sec:archexp}

This case study demonstrates ATLAS for architecture exploration. An architect who proposes a hardblock must choose its configuration and evaluate each candidate on workloads that exercise the block. As an example, we vary the reduction width $k$ of the MVE across 4, 8, and 16, keeping the output width at 8, which gives three variants, MVE-4, MVE-8, and MVE-16, whose properties are listed in Table~\ref{tab:cs1_archs}. We add each variant to a VTR architecture using the methodology described in Section~\ref{sec:method:arch}.
\rev{Adding each variant costs one GEMM IP generator backend target and no changes to the frontend or the DL models, so once a variant exists, every workload for it is generated automatically rather than built by hand.}
This case study asks two questions. First, does one MVE variant dominate, or does the best reduction width depend on the workload? Second, can an architect answer this by generating the workloads with ATLAS rather than building a benchmark by hand for each variant?

\begin{figure*}[t]
    \vspace{-0.2 cm}
    \centering
    \includegraphics[width=\linewidth]{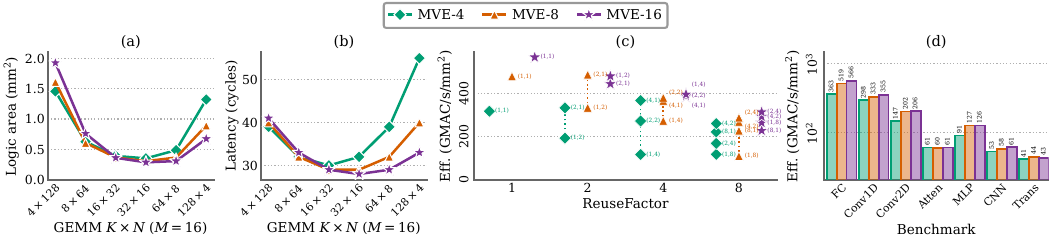}
    \caption{Case study 1 on the MVE-4, MVE-8, and MVE-16 architectures. (a) Logic area and (b) latency of one GEMM ($M = 16$, $K \times N = 512$) as its shape changes from wide to tall. (c) Efficiency of one fixed GEMM ($M = 16$, $K = 128$, $N = 64$) as the ReuseFactor and the fold change; each marker is one fold split, labeled with its ($f_K$, $f_N$). (d) Efficiency of the benchmarks.}
    \label{fig:cs1}
    \vspace{-0.4 cm}
\end{figure*}

\textbf{Experiment \#1:} The first experiment sweeps the shape of a single GEMM ($M = 16$, $K \times N = 512$) from $4 \times 128$ to $128 \times 4$ as shown in Figure~\ref{fig:cs1}a,b. The generator covers the GEMM with parallel cascade chains, one chain per eight output columns and each long enough to cover $K$, so $N$ sets the number of chains and $K$ their length.
Figure~\ref{fig:cs1}a shows the logic area for this sweep.
Two costs set this area: the MVE blocks and the soft-logic shim around them.
\rev{On the left side of the chart, because the $K$ dimension of the GEMM is small, wider MVE variants are underutilized but still pay the full tile area, showing higher total logic area.}
Towards the right side of the chart, the block density decides the area. As Table~\ref{tab:cs1_archs} shows, an MVE-16 block performs 4$\times$ the MACs of an MVE-4 block for only 3.4$\times$ the area, so packing the more multipliers into fewer, larger blocks uses less area.
On the taller GEMM shapes, $N$ falls to a single chain, while $K$ keeps growing and makes that chain longer.
Because a narrower MVE needs more blocks to cover the same $K$, the shim that feeds a longer chain also grows.
At $K=128$, the GEMM on MVE-4 needs a chain of 32 MVEs, against only 8 on MVE-16, and has 2.0$\times$ the area.
Figure~\ref{fig:cs1}b shows latency in cycles for the same sweep. In a cascade chain, a partial sum takes one cycle to pass between successive MVEs, so the latency follows the chain length, which grows with $K$ toward the right.
On the left, at $K=4$, every chain is a single MVE, so they differ only in the latency of the single MVE block, one cycle longer on each wider variant as shown in Table~\ref{tab:cs1_archs}.
Because of its narrower reduction dimension, MVE-4 architecture needs the longest chains and its latency reaches 55 cycles at the $K=128$ GEMM against 40 cycles on MVE-8 and 33 cycles on MVE-16 architectures.

\begin{table}[t]
\centering
\caption{\rev{MVE parameters and block counts of the three MVE architecture variants.}}
\label{tab:cs1_archs}
\footnotesize
\begin{tabular}{l r r r}
\toprule
\textbf{Property} & \textbf{MVE-4} & \textbf{MVE-8} & \textbf{MVE-16} \\
\midrule
MACs per MVE & 32 & 64 & 128 \\
Register file per MVE (Kb) & 2 & 4 & 8 \\
MVE latency (cycles) & 6 & 7 & 8 \\
MVE tile height (rows) & 7 & 8 & 10 \\
MVE tile area (mm$^2$) & 0.012 & 0.022 & 0.041 \\
MACs per mm$^2$ & 2{,}673 & 2{,}962 & 3{,}117 \\
MVE I/O pins & 636 & 668 & 796 \\
\bottomrule
\end{tabular}
\vspace{-0.5 cm}
\end{table}

\textbf{Experiment \#2:} This experiment fixes the GEMM at $M = 16$, $K = 128$, $N = 64$ and sweeps the ReuseFactor and the fold configuration.
The ReuseFactor is the product of a fold along $K$, which sets the length of the cascade chain, and a fold along $N$, which sets the number of such chains. Each ReuseFactor allows several fold splits as shown in Figure~\ref{fig:cs1}c.
A narrow block needs long cascade chains, and the fold configuration has a larger impact here, as folding along $K$ reduces the chain length while folding along $N$ only reduces the number of chains. For wider blocks the chain is already short, so the fold changes little. The fold therefore matters far more on MVE-4, as seen from the dotted green connectors in the figure spanning a wide range. On MVE-4, the best split is 3.1$\times$ as efficient as the worst. Comparatively, on MVE-16, the purple connectors are short and vary by only about 3\%.
Figure~\ref{fig:cs1}d compares the variants on the layer-level benchmarks and the full models. The three variants share the same steady-state interval on each benchmark, so area and $F_{\max}$ decide the efficiency. The denser MVE-16 is the most efficient on the layer benchmarks, by up to 1.56$\times$ (FC) over MVE-4. %
\rev{On the full models, the efficiency of each variant reflects the particular mix of layers in the model.}

\textbf{Takeaways:} \rev{These experiments answer the questions we posed for this case study. First, no single MVE variant dominates, and the best reduction width depends on the workload, including the GEMM shape, the ReuseFactor, the fold configuration, and the layer type. Because each of these properties affects the variants differently, evaluating a proposed hardblock requires exercising it across a wide variety of workloads.
Second, the architect obtained every one of these workloads by generating it with ATLAS, and this ability to generate a wide variety of target workloads, rather than any single best configuration, is the value that the exploration demonstrates.}
Static benchmark suites cannot support such an evaluation. Suites such as Koios~\cite{arora:koios:tcad} and Titan~\cite{murray:titan_bench:trets} contain a fixed set of RTL designs with fixed sizes and shapes, and none of them target a custom hardblock, so an architect must rewrite each design by hand to instantiate the block and repeat that work for every variant.
Koios also provides a synthetic design generator, but its designs target soft logic, cannot instantiate a custom hardblock, and do not offer fine-grained control over the GEMM shape, size, ReuseFactor, and precision. An exploration using such a suite is therefore confined to a few hand-adapted designs and a few hardblock configurations, which cannot reveal how the merit of a variant shifts across GEMM shapes, ReuseFactors, and folds, as Figure~\ref{fig:cs1} does.

\section{Case Study II: Programmability}
\label{sec:casestudy:commercial}
This case study demonstrates how ATLAS can be used to efficiently program existing FPGAs while utilizing hardblocks in their fabrics.
For this case study, we add to ATLAS a backend for the dot-product mode of the DSP58 blocks of the AMD Versal architecture~\cite{dsp58} and implement the generated designs with Vitis HLS~\cite{amd_vitis_hls} and Vivado, without any changes to the frontend.

We use the AMD Versal AI Edge XCVE2802.
In addition to its conventional modes, each DSP58 supports a sum-of-products mode that computes a 3-element dot product of 8-bit integer operands per cycle. Adjacent blocks can be connected by cascade paths that carry partial sums. The backend IP generator composes DSP58 blocks into cascade chains that cover $K$ in steps of three elements, similar to the SOP4 target (Section~\ref{sec:proposal:xilinx_dot_product}) and to the matrix-vector activation unit (MVAU) of FINN~\cite{FINN:umuroglu:fpt2017}, and replicates the chains along $N$ and copies along $M$.
We use Vitis HLS and Vivado 2024.1 with a 2\,ns target clock period.
This case study asks two questions. First, does a standard hls4ml flow use the dot-product mode of DSP58 reliably? Second, how does the explicit hardblock instantiation of ATLAS compare to a vendor dataflow compiler?

\textbf{Experiment \#1:} First, we implement one FC layer with 48 inputs and 16 outputs with both flows, using the io\_stream interface, at ReuseFactors of 1, 2, 3, 4, and 6. The ReuseFactor spreads the 48 products of each output over successive passes, so the number of products accumulated per output in one pass is $48/\text{RF}$. Table~\ref{tab:cs2_infer} reports, for each flow and ReuseFactor, how many DSP58 blocks run in the dot-product mode out of the total, the LUT count, and $F_{\max}$.
\rev{The standard hls4ml flow uses the dot-product mode only at ReuseFactors of 2 and 4, where every DSP58 runs in the dot-product mode. At ReuseFactors of 1, 3, and 6, it uses no DSP58 in the dot-product mode and implements the products in soft logic instead, as constant-weight multipliers at a ReuseFactor of 1 and as multiply-add cells and separate multipliers at ReuseFactors of 3 and 6, resulting in about 11$\times$ more LUTs than the configurations that use the mode.}
The two configurations that use the mode are ones where $48/\text{RF}$ is a multiple of three, but we report this only as an observation for this layer and sweep.
ATLAS instead runs every DSP58 in the dot-product mode at every ReuseFactor, from 256 blocks at a ReuseFactor of 1 down to 48 at a ReuseFactor of 6, and keeps the LUT count between about 1{,}400 and 2{,}300. When $48/\text{RF}$ is not a multiple of three, as at ReuseFactors of 3 and 6, the last block of each cascade chain receives zero-padded operands. ATLAS's explicit mapping through IP generator backend makes the use of the hardblock independent of how the HLS tool interprets the source code of a layer.
The explicit mapping also results in faster frequencies. ATLAS reaches 478 to 511\,MHz at every ReuseFactor, whereas hls4ml reaches only 291 and 293\,MHz at ReuseFactors of 2 and 4, the configurations where it does use the dot-product mode, and 367 to 502\,MHz where does not. At the same ReuseFactor and mode, ATLAS therefore reaches a higher $F_{\max}$ with fewer LUTs.

\begin{table}[t]
\centering
\caption{\rev{Resource usage and $F_{\max}$ (MHz) of one FC layer (48x16) for hls4ml and ATLAS at different ReuseFactors. ATLAS always uses the dot-product mode, whereas hls4ml does not infer in some cases.}}
\label{tab:cs2_infer}
\footnotesize
\begin{tabular}{@{}r rrr | rrr@{}}
\toprule
 & \multicolumn{3}{c}{\textbf{hls4ml}} & \multicolumn{3}{c}{\textbf{ATLAS}} \\
\cmidrule(lr){2-4}\cmidrule(l){5-7}
RF & Dot / DSP & LUT & $F_{\max}$ & Dot / DSP & LUT & $F_{\max}$ \\
\midrule
1 & 0 / 3 & 27{,}307 & 502 & 256 / 256 & 1{,}366 & 480 \\
2 & 128 / 128 & 2{,}378 & 291 & 128 / 128 & 2{,}206 & 500 \\
3 & 0 / 0 & 24{,}825 & 370 & 96 / 96 & 2{,}306 & 478 \\
4 & 64 / 64 & 2{,}477 & 293 & 64 / 64 & 2{,}039 & 508 \\
6 & 0 / 0 & 14{,}986 & 367 & 48 / 48 & 1{,}899 & 511 \\
\bottomrule
\end{tabular}
\vspace{-0.4 cm}
\end{table}

\textbf{Experiment \#2:} To answer the second question, we compare the MLP, the CNN, and the Transformer of Table~\ref{tab:benchmarks} using three flows: the baseline hls4ml flow, ATLAS, and FINN~\cite{FINN:umuroglu:fpt2017}.
Table~\ref{tab:cs2} reports their resource use, $F_{\max}$, and throughput. At this ReuseFactor (1), hls4ml unrolls all the MACs of each input row, and because the weights are 8-bit compile-time constants, the tools implement these multiplications in CLBs instead of DSP58 blocks.
The only exception is the attention score and context products of the Transformer, whose operands are both produced at runtime, for which hls4ml uses 32 DSP58 blocks in the dot-product mode. ATLAS runs all 928 and 162 DSP58 blocks of the MLP and the CNN and 944 of the 976 DSP58 blocks of the Transformer in the dot-product mode, and uses
fewer LUTs than hls4ml on the three models. Both flows reach a similar $F_{\max}$ on the MLP and the CNN, whereas on the Transformer hls4ml reaches 262\,MHz and ATLAS 488\,MHz.

FINN uses the same number of DSP58 blocks in the dot-product mode as ATLAS,
and is close to ATLAS in $F_{\max}$ on all three. Its throughput matches ATLAS on the CNN and the Transformer; on the MLP its interval is 3 cycles against ATLAS's 2, so ATLAS has 1.5$\times$ the throughput.
ATLAS uses far less soft logic, fewer LUTs, flip-flops, and BRAMs across all three models.
\rev{We removed two inefficiencies in FINN's default handling of the Transformer to make the comparison fair. First, its default split and concatenate operators move one head per beat, giving an interval of 160 cycles against ATLAS's 16; rewriting the graph by hand into per-head units and raising the key-transpose parallelism brought it down to 16. Second, its default softmax computes in floating point, which costs far more area; we replaced it with a custom lookup-table operator, as hls4ml does. Table~\ref{tab:cs2} uses these modifications; with FINN's defaults, its Transformer throughput and area would be worse.}
\rev{The remaining gap comes from the non-GEMM logic. FINN implements each requantization and activation as a threshold layer storing up to 511 thresholds per channel, which Vivado places in flip-flops and block RAM, whereas ATLAS reuses the simpler fixed-point shift-and-round requantization of hls4ml. On the Transformer, FINN also adds two transpose units to form the attention scores, whereas ATLAS consumes the key matrix in column-major layout and avoids them.}

\begin{table}[t]
\centering
\caption{Resource usage, $F_{\max}$, and throughput (M inferences / sec) on the DSP58 architecture, using hls4ml, FINN, and ATLAS flows.}
\label{tab:cs2}
\footnotesize
\begin{tabular}{@{}l l *{7}{r}@{}}
\toprule
Model & Flow & LUT & FF & DSP58 & Dot & BRAM & $F_{\max}$ & Thr \\
\midrule
\multirow{3}{*}{MLP} & hls4ml & 69{,}701 & 58{,}492 & 8 & 0 & 0 & 484 & 161.33 \\
 & \rev{FINN} & 17{,}377 & 66{,}169 & 928 & 928 & 0 & 480 & 160.17 \\
 & \textbf{\rev{ATLAS}} & 6{,}292 & 22{,}610 & 928 & 928 & 0 & 482 & 241.10 \\
\midrule
\multirow{3}{*}{CNN} & hls4ml & 13{,}666 & 13{,}747 & 0 & 0 & 0 & 498 & 0.32 \\
 & \rev{FINN} & 5{,}438 & 17{,}075 & 162 & 162 & 5 & 478 & 3.30 \\
 & \textbf{\rev{ATLAS}} & 1{,}852 & 3{,}698 & 162 & 162 & 0 & 490 & 3.34 \\
\midrule
\multirow{3}{*}{Trans.} & hls4ml & 55{,}516 & 62{,}288 & 54 & 32 & 5 & 262 & 3.54 \\
 & \rev{FINN} & 37{,}833 & 113{,}530 & 976 & 944 & 33 & 491 & 30.68 \\
 & \textbf{\rev{ATLAS}} & 11{,}246 & 40{,}246 & 976 & 944 & 10 & 488 & 30.53 \\
\bottomrule
\end{tabular}%
\vspace{-0.6 cm}
\end{table}

\textbf{Takeaways:} \rev{We demonstrated that ATLAS uses the hardblock in every configuration because it instantiates it explicitly, on a commercial device and with the vendor toolchain, and without changes to the frontend.}
\rev{Against FINN, a vendor-supported dataflow framework, ATLAS matches its throughput on two of the three models and exceeds it on the third, uses the same number of DSP58 blocks, and needs far less soft logic, all generated from the same high-level model.}
\rev{For a newly released hardblock, whose vendor CAD support can lag the silicon, a designer can target the block from a high-level model as soon as a backend exists in ATLAS, before the CAD tools can infer or fully support it.}
This means faster adoption and easier migration to new devices.

\section{Conclusion} \label{sec:conclusion}

We presented ATLAS, a retargetable framework that compiles high-level DL models onto FPGAs with DL hardblocks without requiring users to write RTL to utilize the hardblocks.
It uses GEMM as the interface between an architecture-agnostic frontend and an architecture-aware backend.
We demonstrate ATLAS on FPGAs with hardblocks at different granularities: dot-product, matrix-vector, and matrix-matrix.
We also present two case studies, the architecture exploration of a new FPGA hardblock and the programming of a commercial FPGA, using the same framework.
ATLAS thus both programs existing DL-optimized FPGAs and evaluates new ones through a single framework.

\textbf{AI disclosure}: The authors acknowledge the use of AI assistants to assist with manuscript drafting and to support code development and debugging. All core ideas, experimental designs, and scientific conclusions are entirely the original work of the authors.

\begin{acks}
The authors acknowledge the use of AI assistants to assist with manuscript drafting and to support code development and debugging. All core ideas, experimental designs, and scientific conclusions are entirely the original work of the authors.
\end{acks}

\bibliographystyle{ACM-Reference-Format}
\bibliography{refs}

\end{document}